\documentclass[conference]{IEEEtran}
\IEEEoverridecommandlockouts  
\usepackage{cite}
\usepackage{amsmath,amssymb,amsfonts}
\usepackage{hyperref} 
\usepackage{graphicx}
\usepackage[utf8]{inputenc}
\usepackage{textcomp}
\usepackage{enumitem}
\usepackage{booktabs}
\usepackage{multirow}
\usepackage{xcolor}      
\usepackage{colortbl}
\usepackage{tcolorbox}
\tcbuselibrary{skins}

\usepackage{enumitem}
\usepackage{booktabs}
\usepackage[utf8]{inputenc}
\usepackage{textcomp}
\definecolor{heatmaplight}{HTML}{DBEAFE}
\definecolor{heatmapdark}{HTML}{1F4E79}
\usepackage{multirow}
\usepackage{tcolorbox}
\tcbuselibrary{skins}
\usepackage{colortbl}
\usepackage{xcolor}

\begin{document}

\title{Engagement, Affect, and Governance Debt in Rust Request for Comments}

\author{
\IEEEauthorblockN{Elijah Kayode Adejumo}
\IEEEauthorblockA{Department of Computer Science\\
George Mason University\\
Fairfax, VA, USA\\
eadejumo@gmu.edu}
\and
\IEEEauthorblockN{Matteo Vaccargiu}
\IEEEauthorblockA{University of Hohenheim\\
Stuttgart, Germany\\
matteo.vaccargiu@uni-hohenheim.de}
\and
\IEEEauthorblockN{Brittany Johnson}
\IEEEauthorblockA{Department of Computer Science\\
George Mason University\\
Fairfax, VA, USA\\
johnsonb@gmu.edu}
}
\maketitle

\begin{abstract}

Software design decisions in Open Source Software (OSS) emerge through a deliberative process where a proposal is submitted, the community discusses it, and a verdict is eventually reached. Although this deliberative process shapes the direction of widely used software, the dynamics that determine its outcomes remain poorly understood: who needs to engage for a proposal to succeed, how emotional atmosphere signals what is coming, and when deliberation stalls into indefinite deferral rather than converging on a decision. We analyze 1,469 proposals to Rust's Request-for-Comments (RFC) process (2014--2026), covering 57,108 comments posted before each decision.  Our results show that accepted proposals draw broader and more established participation than rejected ones, also having a less negative discussion tone ($r = 0.481$) in discussions. When the same authors with accepted and rejected proposals were compared, the tone of discussion also showed the strongest difference ($r = 0.738$). We also show that postponed proposals form a different profile: they attract as much discussion and as many established participants as accepted proposals, and more than rejected ones, yet their tone resembles that of rejected proposals, and their discussions carry the most confusion across the three groups. We refer to this group as governance debt,  where the deliberation absorbs community attention without converging on a decision. Postponed proposal shows early signs: among those undecided 30 days after submission, those later postponed already show more participation than those later rejected and more confusion than those later accepted. Lastly, we discuss implications for measuring engagement metrics in OSS, and how signs of governance debts can be detected early in other OSS ecosystems such as Python's PEPs, Kubernetes KEPs, and many others.

\end{abstract}

\section{Introduction}
Open source software (OSS) projects decide what their software will become through deliberation. In formal proposal processes such as Python Enhancement Proposals (PEPs), Kubernetes Enhancement Proposals (KEPs), and Rust's Requests for Comments (RFCs), a contributor writes a design proposal, the community discusses it in public, and a team eventually accepts, rejects, or postpones it~\cite{9402135, https://doi.org/10.1002/spe.3128}. These decisions bind a language or platform for years and are hard to reverse, which makes the deliberation behind them a central socio-technical process~\cite{lambiase2024cultural}.

Research on how OSS communities deliberate and come up with a decision has been studied in Python's mailing lists and PEPs~\cite{9402135, https://doi.org/10.1002/spe.3128, sharma2024decisions}, Other studies including why Go proposals are declined ~\cite{kondo2025empirical}, how ecosystems negotiate the cost of breaking changes ~\cite{bogart2016break}, how teams discuss tool adoption~\cite{yin2020team}, and how architectural decisions surface in mailing lists ~\cite{soliman2024exploring}. Pull-request-based studies show that acceptance depends on social and technical factors~\cite {tsay2014influence, gousios2015work}, and research on affect shows that the emotional tone of developer communication relates to process outcomes~\cite {murgia2014developers, ortu2015bullies, novielli2019sentiment}. In this literature, there is no formal measurement for community engagement in OSS, and the decisions analyzed have only two outcomes: a proposal is adopted or it is not. Formal deliberation processes have a third outcome. A postponed proposal is neither accepted nor rejected: the community has invested in deliberating it, yet no decision has been reached. We call this unresolved deliberation \emph{governance debt}, by analogy with technical and social debt ~\cite{tamburri2013social}, because effort is spent now, the decision is deferred, and its cost is carried forward. 

We study engagement, affect and  governance debt in the Rust RFC process, the formal path through which significant changes to Rust are proposed, debated, and decided. The process is meant to provide ``a consistent and controlled path for changes to Rust such that all stakeholders can be confident about the direction of the project''~\cite{RustRFC2024}, and its complete record is public. We examine each discussion through two lenses: \emph{engagement}, meaning how many people take part and how established they are in the community, and \emph{affect}, meaning the tone and emotions expressed in the comments, and lastly we study \emph{governance debt} and its early signs in the deliberation process. 

Thus, our investigation was guided by the following research questions:
\begin{description}
    \item[\textbf{RQ$_1$}] \textit{How do engagement and affect differ across accepted, rejected, and postponed RFCs?}
    \item[\textbf{RQ$_2$}] \textit{Are signs of postponement visible early in deliberation?}
\end{description}

Our findings show that accepted proposals draw broader and more established engagement than rejected ones. We also find that accepted proposals have a less negative tone than rejected ones, and these differences hold when we compare the accepted and rejected proposals of the same author. For postponed proposals, engagement and tone point in different directions. Their engagement looks like that of accepted proposals: they draw as many commenters, although fewer of them are core members. Their tone looks like that of rejected proposals. They also show the most confusion of the three groups. Interestingly, confusion does not separate accepted from rejected proposals \textbf{(RQ$_1$)}.

We also show that signs of governance debt, including more engagement than rejected proposals and more confusion than accepted ones, already appear within 30 days of proposal submission, months before a typical postponed proposal deferral decision is made \textbf{(RQ$_2$)}.


\section{Related Work}
\textbf{Decision-making in OSS proposal processes.} Sharma et al.\ extracted decision rationale from Python's email archives~\cite{9402135}, reconstructed how PEP decisions are made~\cite{https://doi.org/10.1002/spe.3128}, and studied how rationale is expressed in Python decision discussions~\cite{sharma2024decisions}. Kondo et al.\ analyzed why Go proposals are declined and how early their outcome can be predicted~\cite{kondo2025empirical}. Bogart et al.\ showed how three ecosystems negotiate the cost of breaking changes according to their community values~\cite{bogart2016break}, Yin and Filkov examined team discussions during DevOps tool adoption~\cite{yin2020team}, and Soliman traced architectural design decisions from mailing lists to issue trackers~\cite{soliman2024exploring}. These studies explain what is decided and why, largely through the content of discussions, and treat outcomes as adoption or decline. We quantify process signals, namely who participates and how they express themselves, across three outcomes, separate postponement from rejection, and test when the signature of postponement becomes visible.

\textbf{Social factors in contribution acceptance.} Pull-request studies show that contributor reputation, social connections, and prior interaction shape acceptance alongside code quality~\cite{tsay2014influence, gousios2014dataset, gousios2015work, dey2020effect, iyer2019effects}. OSS communities follow a core-periphery structure in which a small core holds disproportionate influence~\cite{crowston2005social, crowston2006hierarchy, steinmacher2015social}. We measure participants' standing at the time each proposal is submitted and hold author identity constant with within-author comparisons.

\textbf{Affect in software engineering.} Emotions are detectable in software artifacts and relate to issue resolution time, question answering, and communication quality~\cite{murgia2014developers, ortu2015bullies, calefato2018ask, islam2018sentistrength}. Emotional communication also differs across programming-language communities with different governance histories, including Rust's repository~\cite{10.1145/3846190}. This work has focused on issues, code review, and Q\&A, and has shown that general-purpose sentiment tools can misread technical text~\cite{novielli2019sentiment}. We extend affect analysis to extended governance deliberation.

\textbf{Debt and governance.} Technical debt describes deferred engineering work; social debt describes the cost created by suboptimal social and organizational structures in development communities~\cite{tamburri2013social}. Governance research has examined OSS governance documents, institutions, and contributor roles~\cite{yin2022open, yan2023github, gerosa2021shifting, trinkenreich2020hidden,adejumo2026commits}. Governance debt differs from social debt in its unit: it attaches to an individual proposal in a formal decision process and can be observed in that proposal's discussion.

\section{Methodology}

\subsection{Data and Outcome Labels}
We cloned the Rust RFC repository, in which every proposal is submitted as a pull request (PR), and collected all PR comments through the GitHub REST API. A merged PR is labeled \emph{accepted}, a closed PR with the repository's \texttt{postponed} label is labeled \emph{postponed}, and any other closed PR is labeled \emph{rejected}. We excluded 18 PRs withdrawn by their authors, 36 PRs labeled \texttt{not-rfc}, three PRs whose final-comment-period disposition label contradicts their outcome (e.g., a closed PR labeled \texttt{disposition-merge}), and 15 accepted RFCs whose PR lacks creation or merge dates. 

The final corpus contains 1,469 proposals submitted between March 2014 and March 2026 (609 accepted, 758 rejected, 102 postponed) with 57,108 comments by 2,209 people. Comments by bots (\texttt{rfcbot}, \texttt{rust-highfive}, \texttt{bors}, \texttt{bors-servo}, \texttt{rust-rfcbot}, \texttt{rustbot}, and \texttt{renovate[bot]}) were removed.

\subsection{Engagement Metrics}
OSS projects are frequently characterized as meritocracies, in which contribution decisions are driven by technical quality. Tsay et al.~\cite{tsay2014influence} challenged this assumption, demonstrating that social factors, including the contributor's activity history, predict whether a contribution is accepted independently of its technical merit. Social barriers that prevent newcomers from making their first contribution have also been studied in detail~\cite{steinmacher2015social}. These findings suggest that open source, commonly portrayed as a meritocracy~\cite{kondo2025empirical}, has a complex social structure beneath it, which motivates the study of engagement dynamics.

To support precise interpretation and reuse, we give each engagement metric a description and a formal definition, each grounded in established network constructs~\cite{freeman1978centrality, crowston2006hierarchy}. Let $\mathcal{R}$ denote the corpus of 1,469 RFC proposals. For proposal $r \in \mathcal{R}$ submitted at time $t_r$, let $C(r) = \langle c_1, c_2, \ldots, c_n \rangle$ denote the time-ordered sequence of human comments on proposal $r$ (for RQ$_2$, those posted in an early window), and let $\tilde{C}(r)$ denote the set of their authors. For each participant $p$, we define their prospective network degree $d_t(p)$ as the number of distinct proposals they had commented on before time $t$:
\begin{equation}
  d_t(p) = \left|\{r' \in \mathcal{R} : p \text{ commented on } r' \text{ before } t\}\right|
  \label{eq:degree}
\end{equation}
Counting only earlier comments ensures that a participant's degree reflects their governance standing at the time of deliberation.

\textbf{Review Duration} measures the time from RFC submission to the final governance decision: the number of calendar days between the PR's creation and either its merge (accepted proposals) or its close (rejected and postponed proposals).

\textbf{Unique Commenters} counts the distinct human participants who commented on a proposal. It operationalizes the breadth of community engagement, that is, how many distinct voices a proposal drew into the discussion: $\text{UC}(r) = |\tilde{C}(r)|$. We also report the number of comments, $|C(r)|$.

\textbf{Influence Score} is the sum of the prospective network degrees of a proposal's unique commenters. Degree centrality is a foundational measure of network influence~\cite{freeman1978centrality, wasserman1994social}, operationalized here as participation volume following Crowston and Howison's approach to measuring hierarchy in OSS communication networks~\cite{crowston2006hierarchy}:
\begin{equation}
  \text{INF}(r) = \sum_{p \,\in\, \tilde{C}(r)} d_{t_r}(p)
  \label{eq:inf}
\end{equation}
A commenter who had participated in many RFC discussions before the proposal contributes more to $\text{INF}(r)$ than one who had participated in few.

\textbf{Echo Score} is the fraction of a proposal's commenters who belong to the governance core, the most active participants in RFC discussions. To set the size of this core empirically, we first calculated the median number of unique commenters per proposal in our corpus (Mdn\,=\,10) and used it as the threshold: the governance core $\mathcal{G}_{t_r}$ consists of the $k = 10$ participants with the highest prospective network degree at the time proposal $r$ is submitted. We define the core at submission time, rather than over the whole corpus, so that a participant's future activity cannot make them a core member for earlier proposals. Across the corpus, the ten participants who commented on the most proposals make up 0.45\% of the 2,209 participants yet account for 17.9\% of all comment participation in the corpus.

Echo Score operationalizes the degree to which a proposal attracted insider engagement: a score of 0 indicates that no core member commented, and a score of 1 that every commenter was a core member:

\begin{equation}
  \text{ECHO}(r) =
  \begin{cases}
    \dfrac{|\tilde{C}(r) \cap \mathcal{G}_{t_r}|}{|\tilde{C}(r)|} & \text{if } \tilde{C}(r) \neq \emptyset \\[8pt]
    0 & \text{otherwise}
  \end{cases}
  \label{eq:echo}
\end{equation}

\textbf{First Commenter Degree} is the network degree of the first person who comments on the RFC. It operationalizes the authority of the opening voice, the participant who frames the initial direction of the discussion. The significance of first responses in OSS contribution processes is established~\cite{assavakamhaenghan2023does, yue2022off}, and we test whether the centrality of the first commenter carries signal beyond that of the broader commenter pool:
\begin{equation}
  \text{FCD}(r) = d_{t_r}(p_1)
  \label{eq:fcd}
\end{equation}
where $p_1$ is the author of $c_1$, the earliest comment in $C(r)$.

\subsection{Affect Metrics}
RFC discussions are extended deliberative exchanges in which community members express enthusiasm, raise concerns, signal confusion, and register approval or disapproval over days, weeks, and sometimes months before a governance decision is reached. We characterize their emotional dynamics with two complementary NLP pipelines applied to every comment.

\textbf{Sentiment Analysis:} We apply SiEBERT ({siebert/sentiment-roberta-large-english})~\cite{hartmann2023more}, a RoBERTa-large sentiment classifier that is fine-tuned on 15 datasets spanning diverse domains, resulting in strong generalization; we use it as published, without further training. The model assigns each comment $c$ a sentiment score between [-1, +1] ranging negative to positive. 

We define the \textbf{Governance Tone Trajectory (GTT)} of proposal $r$ as the mean sentiment score across its comments:
\begin{equation}
  \text{GTT}(r) = \frac{1}{|C(r)|}
  \sum_{c \,\in\, C(r)} s(c)
  \label{eq:gtt}
\end{equation}

GTT operationalizes the overall emotional atmosphere of the discussion: values near $+1$ indicate predominantly positive sentiment, values near $-1$ predominantly negative sentiment, and values near $0$ a balanced or neutral discussion.

\textbf{Emotion Sentiment Analysis:} 
GoEmotions-based classifiers have been used to study emotions in open-source issue comments, where confusion is among the most frequent emotions ~\cite{VACCARGIU2026108003}. We apply a BERT model trained on GoEmotions~\cite{demszky2020goemotions} ({monologg/bert-base-cased-goemotions-original}) to each comment. The model classifies text across 28 fine-grained emotion categories, producing a probability $p_e(c) \in [0,1]$ for each emotion $e$ per comment $c$. For each proposal $r$ we aggregate to the proposal level by taking the mean probability across its comments:
\begin{equation}
  \bar{p}_e(r) = \frac{1}{|C(r)|}
  \sum_{c \,\in\, C(r)} p_e(c)
  \label{eq:goe_mean}
\end{equation}
This yields 28 proposal-level emotion scores per RFC.

\subsection{Analysis}

\textbf{RQ$_1$: How do engagement and affect differ across accepted, rejected, and postponed RFCs?}

We compare the three outcome groups pairwise with the Mann-Whitney $U$ test~\cite{mann1947test} and report the rank-biserial correlation $r$ as effect size ~\cite{kerby2014simple}, adjusting $p$-values within each table with the Benjamini-Hochberg procedure ~\cite{benjamini1995controlling}. 

Authors who are well known may attract more and more established commenters regardless of their proposal. To hold author identity constant, we compare authors who have both accepted and rejected proposals with the Wilcoxon signed-rank test ~\cite{wilcoxon1945individual}. In the author-median design, we compare the median of each author's accepted proposals with the median of their rejected ones (118 authors). Because an author's standing changes over time, we also pair each author's two proposals with different outcomes that were submitted closest in time. We run both designs for every pair of outcomes.

\textbf{RQ$_2$: Are signs of postponement visible early in deliberation?} We recompute the measures over comments posted in the first 30 and 60 days after proposal submission. To test early visibility, we restrict each window to proposals still undecided when it ends (30 days: 430 accepted, 442 rejected, 73 postponed; 60 days: 291, 352, and 64). As the 60-day group is a subset of the 30-day group, differences between windows could reflect which proposals remain open rather than change over time. We therefore also measure the proposals still undecided at 60 days at both points.

\section{Results}

\subsection*{\textbf{RQ$_1$: How do engagement and affect differ across accepted, rejected, and postponed RFCs?}}
\label{sec:rq1}

\textbf{Review Duration:} We first characterize how long governance decisions take. Accepted and rejected proposals were decided on similar timescales: the median was 54.7 days for accepted and 49.5 days for rejected proposals (Mean\,=\,115.7 vs.\ 153.3), a small but significant difference ($p = 0.016$, $r = 0.076$). Postponed proposals, by contrast, were the outliers, with a median time of 135.3 days before a postponement decision is reached (Mean\,=\,314.5; $p {<} 0.001$, $r = 0.225$ vs.\ accepted and $r = 0.283$ vs.\ rejected). We also see that dispersion widens across the three groups (IQR\,=\,104.4, 167.9, and 560.3 days for accepted, rejected, and postponed), revealing a long right tail of proposals that accumulate governance debt over prolonged periods without resolution.

\textbf{Unique Commenters:} Our results show that the accepted proposals attracted a median of 11 unique commenters compared to 8 for rejected proposals, with a statistically significant difference ($p {<} 0.001$, $r = 0.237$). Postponed proposals, on the other hand, matched accepted proposals exactly on median commenter count (Median\,=\,11, $p = 0.994$, $r = 0.000$, negligible), while rejected proposals were below postponed proposals ($p < 0.001$, $r = 0.238$). We also observed that the number of comments follows the same pattern with (Median\,=\,28, 17, and 27.5 for accepted, rejected, and postponed). These findings suggest that the similarity in engagement (volume of participation) across postponed and accepted proposals alone does not determine outcomes: both groups attract comparable communities, yet only one resolves. Table ~\ref{tab:uc} shows the descriptive statistics and pairwise Mann-Whitney $U$ test results across the three outcome groups.

\begin{table}[t]
\centering
\caption{Unique Commenters across RFC outcome groups and pairwise Mann-Whitney $U$ test results ($p$-values Benjamini--Hochberg adjusted).}
\label{tab:uc}
\begin{tabular}{lrrrrr}
\toprule
\textbf{Group}
  & \textbf{Mean}
  & \textbf{Median}
  & \textbf{Comparison}
  & \textbf{$p$-value}
  & \textbf{$r$} \\
\midrule
Accepted  & 14.4 & 11
  & Acc vs Rej & ${<}0.001$ & 0.237 \\
Rejected  & 10.5 & 8
  & Acc vs Post & $0.994$ & 0.000 \\
Postponed & 15.4 & 11
  & Rej vs Post & ${<}0.001$ & 0.238 \\
\bottomrule
\end{tabular}
\end{table}

\textbf{Influence Score} 
Our findings show that accepted proposals attracted commenters with substantially higher prospective network centrality (Median\,=\,775) than rejected proposals (Median\,=\,433.5), a statistically significant difference ($p {<} 0.001$, $r = 0.316$). Postponed proposals sit between the two groups, with a median score of 663.5, which is significantly above rejected ($p < 0.001$, $r = 0.236$) but not significantly different from accepted ($p = 0.358$, $r = 0.071$, negligible).  We show the descriptive statistics and pairwise Mann-Whitney $U$ test results in Table ~\ref{tab:inf}.

\begin{table}[h]
\centering
\caption{Influence Score across RFC outcome groups and pairwise Mann-Whitney $U$ test results ($p$-values Benjamini--Hochberg adjusted).}
\label{tab:inf}
\begin{tabular}{lrrrrr}
\toprule
\textbf{Group}
  & \textbf{Mean}
  & \textbf{Median}
  & \textbf{Comparison}
  & \textbf{$p$-value}
  & \textbf{$r$} \\
\midrule
Accepted  & 880.5 & 775
  & Acc vs Rej & ${<}0.001$ & 0.316 \\
Rejected  & 555.8 & 433.5
  & Acc vs Post & $0.358$ & 0.071 \\
Postponed & 829.0 & 663.5
  & Rej vs Post & ${<}0.001$ & 0.236 \\
\bottomrule
\end{tabular}
\end{table}

\textbf{Echo Score} The participation of the governance core in proposals reveals that accepted proposals had a higher median Echo Score (Median\,=\,0.190) than both rejected (Median\,=\,0.182; $p = 0.015$, $r = 0.091$) and postponed proposals (Median\,=\,0.143; $p = 0.022$, $r = 0.167$). Rejected and postponed proposals were indistinguishable on Echo Score ($p = 0.463$, $r = 0.054$). We show the descriptive statistics and pairwise Mann-Whitney $U$ test results in table~\ref{tab:echo}.

\begin{table}[h]
\centering
\caption{Echo Score across RFC outcome groups and pairwise Mann-Whitney $U$ test results ($p$-values Benjamini--Hochberg adjusted).}
\label{tab:echo}
\begin{tabular}{lrrrrr}
\toprule
\textbf{Group}
  & \textbf{Mean}
  & \textbf{Median}
  & \textbf{Comparison}
  & \textbf{$p$-value}
  & \textbf{$r$} \\
\midrule
Accepted  & 0.229 & 0.190
  & Acc vs Rej & $0.015$ & 0.091 \\
Rejected  & 0.202 & 0.182
  & Acc vs Post & $0.022$ & 0.167 \\
Postponed & 0.184 & 0.143
  & Rej vs Post & $0.463$ & 0.054 \\
\bottomrule
\end{tabular}
\end{table}

\textbf{First Commenter Degree} Operationalizing the authority of the opening voice in proposals, our results show that accepted proposals were opened by commenters with higher prospective network centrality (Median\,=\,38) than rejected proposals (Median\,=\,28; $p < 0.001$, $r = 0.141$). Postponed proposals show a lower prospective network centrality score with Median = 27.5; however, it is not a significant difference from accepted proposals ($p = 0.062$, $r = 0.135$). Rejected and postponed proposals were indistinguishable on opening-commenter centrality ($p = 0.968$, $r = 0.004$). Table~\ref{tab:fcd} shows the descriptive statistics and pairwise Mann-Whitney $U$ test results.

\begin{table}[t]
\centering
\caption{First Commenter Degree across RFC outcome groups and pairwise Mann-Whitney $U$ test results ($p$-values Benjamini--Hochberg adjusted).}
\label{tab:fcd}
\begin{tabular}{lrrrrr}
\toprule
\textbf{Group}
  & \textbf{Mean}
  & \textbf{Median}
  & \textbf{Comparison}
  & \textbf{$p$-value}
  & \textbf{$r$} \\
\midrule
Accepted  & 80.7 & 38
  & Acc vs Rej & ${<}0.001$ & 0.141 \\
Rejected  & 51.7 & 28
  & Acc vs Post & $0.062$ & 0.135 \\
Postponed & 56.0 & 27.5
  & Rej vs Post & $0.968$ & 0.004 \\
\bottomrule
\end{tabular}
\end{table}

\textbf{Within-Author Matched Pairs:}
\label{sec:matched_pairs}
Across 118 authors who submitted both accepted and rejected proposals, among the engagement metrics, the unique Commenters ($W = 2567.0$, $p = 0.034$) and Influence Score ($W = 2194.0$, $p = 0.001$) both survived reputation control. This implies that when the same author submits both accepted and rejected proposals, their accepted proposals consistently attracted more commenters ($+2.0$ median difference, $r = 0.243$) and higher-centrality commenters ($+144.5$, $r = 0.375$). Echo Score ($W = 2930.0$, $p = 0.405$) and First Commenter Degree ($W = 3076.0$, $p = 0.345$) did not survive this reputation control.

Governance Tone Trajectory (GTT) showed the biggest within-author difference ($W = 919.0$, $p {<} 0.001$, $r = 0.738$). Because an author's influence and centrality scores change over time, we also paired each author's accepted and rejected proposals submitted closest in time (median gap 62 days): GTT also differs ($p < 0.001$, $r = 0.599$), whereas the engagement differences weaken (Influence Score $p = 0.055$, $r = 0.250$; Unique Commenters $p = 0.330$, $r = 0.114$). 

Our results also show that fewer authors had both accepted and postponed proposals (40), and 61 had both rejected and postponed proposals. Authors with postponed proposals drew more unique commenters ($p = 0.005$, $r = 0.490$) and higher Influence Scores ($p = 0.015$, $r = 0.401$) than their rejected ones, and a more negative GTT than their accepted ones ($p < 0.001$, $r = 0.761$), while confusion did not differ within authors in either comparison ($r = 0.080$ and $0.071$). Table~\ref{tab:matched} shows the descriptive results across measured metrics.

\begin{table}[t]
\centering
\caption{Within-author matched pairs analysis. Wilcoxon signed-rank test, $n = 118$ authors. Acc = median of author's accepted proposals; Rej = median of author's rejected proposals (time-matched: the accepted and rejected proposal submitted closest in time); $p$-values Benjamini--Hochberg adjusted; $r$ = matched-pairs rank-biserial correlation.}
\label{tab:matched}
\resizebox{\columnwidth}{!}{%
\begin{tabular}{lrrrrrr}
\toprule
\textbf{Metric} & \textbf{Acc} & \textbf{Rej}
  & \textbf{Diff} & \textbf{$W$} & \textbf{$p$-value} & \textbf{$r$} \\
\midrule
\multicolumn{7}{l}{\textit{Author medians:}} \\
Unique Commenters  & 11.0 & 9.8 & +2.0 & 2567.0 & $0.034$ & +0.243 \\
Influence Score    & 749.0 & 500.3 & +144.5 & 2194.0 & $0.001$ & +0.375 \\
Echo Score         & 0.200 & 0.195 & +0.004 & 2930.0 & $0.405$ & +0.090 \\
First Comm. Degree & 40.3 & 37.5 & +1.0 & 3076.0 & $0.345$ & +0.109 \\
GTT                & $-$0.038 & $-$0.279 & +0.256 & 919.0 & ${<}0.001$ & +0.738 \\
\midrule
\multicolumn{7}{l}{\textit{Time-matched pairs (median gap 62 days):}} \\
Unique Commenters  & 11.0 & 10.0 & +1.5 & 2902.5 & $0.330$ & +0.114 \\
Influence Score    & 748.0 & 584.0 & +43.0 & 2632.5 & $0.055$ & +0.250 \\
Echo Score         & 0.205 & 0.167 & +0.052 & 2576.5 & $0.212$ & +0.171 \\
First Comm. Degree & 34.5 & 35.0 & +2.5 & 2834.0 & $0.330$ & +0.120 \\
GTT                & $-$0.023 & $-$0.271 & +0.263 & 1406.0 & ${<}0.001$ & +0.599 \\
\bottomrule
\end{tabular}%
}
\end{table}

\textbf{Governance Tone Trajectory (GTT):} Our results show that accepted proposals had a near-neutral overall discussion tone (Median\,=\,$-$0.039) while rejected proposals were more negative (Median\,=\,$-$0.276), making them the  largest difference we observed ($p {<} 0.001$, $r = 0.481$). 
Postponed proposals were similarly negative (Mdn\,=\,$-$0.217) and significantly different from accepted proposals ($p {<} 0.001$, $r = 0.440$), while rejected and postponed proposals were indistinguishable on overall tone ($p = 0.162$, $r = 0.102$).

\textbf{Emotion Sentiment Analysis:} Across the 28 GoEmotions dimensions, we organize the results into three tiers as shown in Table~\ref{tab:goe_screening}: acceptance signals (significant for Acc vs Rej, with $r \geq 0.10$), governance debt signals (significant for Acc vs Post, $r \geq 0.10$), and signals not significant in any comparison. 

We found that excitement ($r = 0.266$) is the strongest named-emotion signal of acceptance, followed by joy ($r = 0.229$), and admiration ($r = 0.186$). Confusion emerges as the emotional signature of governance debt: it does not distinguish accepted from rejected proposals ($p = 0.186$, $r = 0.049$) but specifically marks proposals heading toward deferral ($p = 0.006$, $r = 0.201$ vs.\ accepted); its difference from rejected proposals ($r = 0.134$) is significant only before adjustment (unadjusted $p = 0.027$; adjusted $p = 0.061$).

Two other emotions, disappointment and embarrassment, are higher in postponed discussions than in both accepted discussions ($r = 0.171$ and $0.162$) and rejected discussions ($r = 0.164$ and $0.151$). At the same time, postponed discussions show more excitement, joy, and optimism than rejected ones ($r = 0.185$, $0.159$, and $0.234$), and on these three emotions they do not differ significantly from accepted ones. In short, postponed discussions combine the enthusiasm of accepted proposals with more disappointment and embarrassment than either group. The full statistics for all 28 emotions and all comparisons are available in the replication package~\cite{rrgc2026}.

\begin{table}[t]
\centering
\caption{GoEmotions signal screening, grouped by
governance dimension. Medians are per-proposal mean emotion probabilities in percent; $p$-values Benjamini--Hochberg adjusted.}
\label{tab:goe_screening}
\resizebox{\columnwidth}{!}{%
\begin{tabular}{lrrrr}
\toprule
\textbf{Emotion}
  & \textbf{Acc Mdn}
  & \textbf{Rej Mdn}
  & \textbf{Post Mdn}
  & \textbf{$r$} \\
\midrule
\multicolumn{5}{l}{\textit{Acceptance signals
  --- ranked by Acc vs Rej $r$
  (all $p{<}0.001$):}} \\
\rowcolor{blue!8}
excitement     & 0.106 & 0.070 & 0.102 & 0.266 \\
joy            & 0.070 & 0.051 & 0.066 & 0.229 \\
admiration     & 2.207 & 0.750 & 2.317 & 0.186 \\
pride          & 0.050 & 0.041 & 0.046 & 0.177 \\
caring         & 0.132 & 0.108 & 0.133 & 0.158 \\
desire         & 0.191 & 0.141 & 0.188 & 0.142 \\
approval       & 9.862 & 8.617 & 8.422 & 0.124 \\
optimism       & 3.213 & 2.266 & 4.333 & 0.117 \\
\midrule
\multicolumn{5}{l}{\textit{Governance debt signals
  --- ranked by Acc vs Post $r$
  (all $p{<}0.05$):}} \\
\rowcolor{orange!8}
confusion      & 11.046 & 11.897 & 13.553 & 0.201 \\
disappointment & 0.289 & 0.283 & 0.503 & 0.171 \\
amusement      & 0.183 & 0.171 & 0.219 & 0.171 \\
embarrassment  & 0.085 & 0.086 & 0.102 & 0.162 \\
nervousness    & 0.058 & 0.057 & 0.082 & 0.152 \\
disapproval    & 1.684 & 2.041 & 2.011 & 0.151 \\
realization    & 3.004 & 3.007 & 3.807 & 0.147 \\
\midrule
\multicolumn{5}{l}{\textit{Not significant
  in any comparison:}} \\
\multicolumn{5}{l}{\footnotesize
  anger, annoyance, disgust, fear, grief, sadness, surprise, neutral} \\
\bottomrule
\end{tabular}%
}
\end{table}

\begin{figure}
    \centering
    \includegraphics[width=\columnwidth]{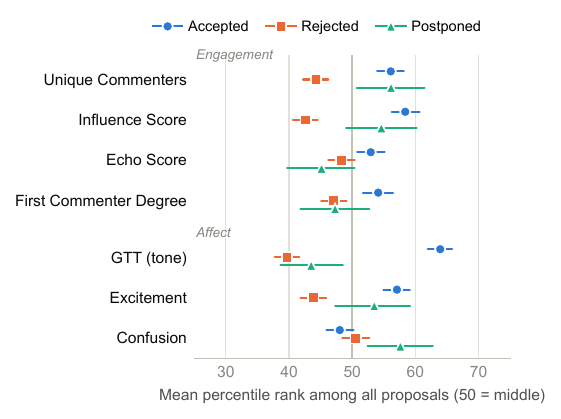}
    \caption{Outcome profiles. For each metric, every proposal's percentile rank among all 1,469 proposals}
    \label{fig:profile_rq1}
\end{figure}

\textbf{Postponed Proposals:} Taken together, we find that postponed proposals combine features of both the reject and accepted groups. On engagement they resemble accepted proposals, with as many unique commenters and comments and as high an Influence Score, and exceed rejected proposals ($r = 0.234$--$0.238$); fewer of their commenters, however, belong to the governance core ($r = 0.167$ vs.\ accepted), as in rejected proposals. On tone,  they resemble rejected proposals, and their discussions carry the most confusion, disappointment, and embarrassment of the three groups, alongside the enthusiasm of accepted ones. 

To compare all metrics on one scale, we show in figure ~\ref{fig:profile_rq1} each outcome group by its average percentile rank. For each metric, we rank all proposals from lowest (0) to highest (100) and average the ranks within each group; a group at 50 is typical of the whole corpus, and a group further right scores higher than most proposals.

\begin{tcolorbox}[
  colback=heatmaplight,
  colframe=heatmapdark,
  coltitle=white,
  fonttitle=\bfseries,
  title=Summary --- RQ1
]
Accepted proposals drew broader participation (Mdn\,=\,11 vs.\ 8 unique commenters, $r = 0.237$), higher-centrality commenters ($r = 0.316$), and a less negative tone (GTT $r = 0.481$) than rejected ones; all three survive the within-author comparison, GTT most robustly ($r = 0.738$; time-matched $r = 0.599$). Postponed proposals are engaged like accepted ones but with fewer governance-core members, toned like rejected ones, and carry the most confusion ($r = 0.201$ vs.\ accepted).
\end{tcolorbox}

\subsection*{\textbf{RQ$_2$: Are signs of postponement visible early in deliberation?}}
\label{sec:rq2}
Our results show that  at day 30, proposals that will later be postponed already have more discussion than those that will later berejected (Median\,=\,21 vs.\ 14 comments; $p = 0.022$, $r = 0.199$) and a higher Influence Score (Median\,=\,517 vs.\ 357; $p = 0.022$, $r = 0.195$), 
Also, at day 30, postponed proposals are at the level of later-accepted proposals (Median\,=\,17 comments, and  Influence Score 539.5). 
Postponed proposals also carry the most confusion early on (Median\,=\,0.156, vs.\ 0.122 for later-accepted and 0.133 for later-rejected proposals), significantly more than later-accepted proposals ($p = 0.015$, $r = 0.219$); However, there is no noticeable difference early on in confusion between later-postponed and later-rejected proposals ($p = 0.098$, $r = 0.144$). 

At the same point, confusion does not separate later-accepted from later-rejected proposals ($p = 0.113$, $r = 0.071$), while GTT ($r = 0.232$), Influence Score ($r = 0.231$), and excitement ($r = 0.174$) do. Echo Score does not separate postponed proposals from either group in either window.
The  table~\ref{tab:early} shows the comparisons among proposals still undecided at day 30 and day 60.

\begin{table}[h]
\centering
\caption{Proposals still undecided at day 30 and day 60, measured over the comments posted so far. (P-values after Benjamini--Hochberg adjustment within each window.)}
\label{tab:early}
\resizebox{\columnwidth}{!}{%
\begin{tabular}{lrrrrrr}
\toprule
\textbf{Metric}
  & \textbf{Acc Mdn}
  & \textbf{Rej Mdn}
  & \textbf{Pst Mdn}
  & \textbf{A/R $r$}
  & \textbf{A/P $r$}
  & \textbf{R/P $r$} \\
\midrule
\multicolumn{7}{l}{\textit{Day 30 ($n$ = 430/442/73):}} \\
Comments           & 17 & 14 & 21
  & \textbf{0.105} & 0.091 & \textbf{0.199} \\
Unique Commenters  & 8 & 7 & 8
  & \textbf{0.091} & 0.051 & 0.141 \\
Influence Score    & 539.5 & 357 & 517
  & \textbf{0.231} & 0.041 & \textbf{0.195} \\
Echo Score         & 0.167 & 0.125 & 0.125
  & \textbf{0.096} & 0.137 & 0.035 \\
GTT                & $$-$$0.117 & $$-$$0.267 & $$-$$0.231
  & \textbf{0.232} & 0.152 & 0.099 \\
Excitement         & .00088 & .00067 & .00072
  & \textbf{0.174} & 0.082 & 0.087 \\
Confusion          & .12156 & .13316 & .15597
  & 0.071 & \textbf{0.219} & 0.144 \\
\midrule
\multicolumn{7}{l}{\textit{Day 60 ($n$ = 291/352/64):}} \\
Comments           & 21 & 16 & 27.5
  & \textbf{0.176} & 0.062 & \textbf{0.241} \\
Unique Commenters  & 9 & 8 & 10
  & \textbf{0.154} & 0.021 & 0.178 \\
Influence Score    & 658 & 395.5 & 646
  & \textbf{0.281} & 0.008 & \textbf{0.294} \\
Echo Score         & 0.143 & 0.125 & 0.118
  & 0.046 & 0.100 & 0.040 \\
GTT                & $$-$$0.139 & $$-$$0.234 & $$-$$0.249
  & \textbf{0.165} & 0.151 & 0.023 \\
Excitement         & .00096 & .00071 & .00087
  & \textbf{0.186} & 0.071 & 0.101 \\
Confusion          & .12990 & .13316 & .14710
  & 0.029 & 0.175 & 0.132 \\
\bottomrule
\end{tabular}%
}
\end{table}

\begin{figure}
    \centering
    \includegraphics[width=\columnwidth]{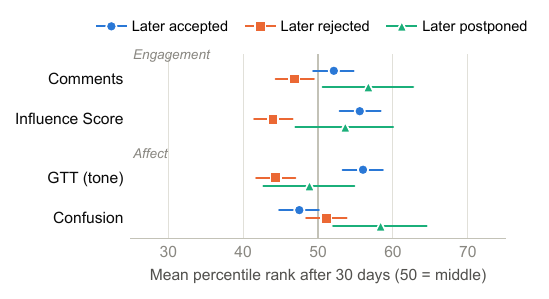}
    \caption{Outcome profiles. For each metric, every proposal's percentile rank among 945 proposals still undecided at day 30.}
    \label{fig:profile}
\end{figure}
We also find that at day 60, the engagement metrics separates later-postponed from later-rejected proposals more (Influence Score $p = 0.001$, $r = 0.294$), whereas the confusion differences are of similar sizes ($r = 0.132$--$0.175$). Comparing the 30-day and 60-day timelines shows that the day-60 pattern was already present at day 30: for proposals still undecided at day 60, their day-30 comments already separate later-postponed from later-rejected proposals on Influence Score ($p = 0.007$, $r = 0.269$) and comments ($p = 0.010$, $r = 0.246$). These findings suggest that the 60-day window adds little difference.

\begin{tcolorbox}[
  colback=heatmaplight,
  colframe=heatmapdark,
  coltitle=white,
  fonttitle=\bfseries,
  title=Summary --- RQ2
]
Within 30 days, proposals that will be postponed already attract more engagement than those that will be rejected (Influence Score $r = 0.195$) and more confusion than those that will be accepted ($r = 0.219$). At that point confusion does not separate eventual acceptance from rejection ($r = 0.071$), so it signals stalling rather than failure.
\end{tcolorbox}

\section{Discussion}

\textbf{Deliberative decision-making:} Studies of how OSS communities decide have largely treated outcomes as adopted or declined ~\cite{9402135, https://doi.org/10.1002/spe.3128, kondo2025empirical}. Our results show that postponement is not a mild form of rejection since postponed proposals draw more engagement than rejected ones (Unique Commenters $r = 0.238$) and differ from accepted ones in tone ($r = 0.440$) and confusion ($r = 0.201$). 
Merging them into "not accepted" would mix two different situations, a proposal that never gained support and one that gained support but could not reach a decision. Studies and datasets of proposal processes, such as Python's PEPs, Kubernetes KEPs, and Go proposals, could therefore keep deferral as an outcome of its own.

\textbf{Social factors: who joins the discussion:} 

Pull-request research shows that social factors such as reputation and previous interaction shape acceptance alongside technical merit ~\cite{tsay2014influence, gousios2015work, dey2020effect}. We see a similar pattern in governance deliberation: accepted proposals draw more and better-connected commenters, even when the same author's proposals are compared. When an author's proposals submitted close in time are paired, however, the engagement gap weakens (Influence Score $r = 0.250$, $p = 0.055$) while the tone gap remains ($r = 0.599$). Part of the engagement advantage may thus follow an author's standing at the time, whereas tone appears to stay tied to the proposal itself. Our findings thus provide insights into how influence, tone, and timing all shape deliberation and its outcomes.

\textbf{Core-periphery structure and decisions:} Research on OSS communities shows that a small core holds most influence ~\cite{crowston2005social, crowston2006hierarchy} but rarely links that structure to specific decisions. Our Echo Score results make this link: postponed proposals draw broad and established participation, yet fewer members of the governance core than accepted proposals ($r = 0.167$), at the level of rejected ones. These findings suggest broad community attention does not appear to replace the attention of the few people who usually carry a proposal to a decision.

\section{Threats to Validity}
\textbf{Construct Validity:} 
Our emotion measures are derived from models in the general-domain not specifically trained in software-engineering discourse, where technical terms can carry meanings different from those of everyday language ~\cite{novielli2019sentiment}. We mitigate this threat through (1) a large observed effect size for GTT ($r = 0.481$), making random mis-classification an unlikely explanation, (2) a three-class sentiment model that reproduces the tone difference (accepted vs.\ rejected $r = 0.378$; within authors $r = 0.697$), and (3) analyses based on relative differences across outcome groups within the same discourse setting. Nevertheless, we interpret absolute emotion magnitudes cautiously and encourage future domain-specific validation.

\textbf{ Internal Validity:}
The within-author matched-pairs design holds author identity constant, controlling for reputation, experience, and network position,
but not proposal quality: an author's accepted and rejected proposals may differ in intrinsic merit. We therefore do not claim engagement
causes acceptance independent of quality, only that it carries signal not reducible to author reputation.

\textbf{External Validity:}
As a single-ecosystem study, we do not claim statistical generalization; our goal is analytical generalization from a case to a theory~\cite{yin2009case}. We do not expect Rust-specific effect sizes to transfer. Rather, the transferable contribution is the set of mechanisms: engagement carries signal beyond author reputation, emotional dynamics distinguish governance outcomes, and governance debt is distinct from rejection. We therefore expect the theory to extend to formal deliberative governance processes such as Python PEPs, Swift Evolution, Kubernetes KEPs, and standards bodies, while not necessarily applying to informal, closed, or single-maintainer projects. Cross-governance replication remains necessary to establish the breadth of these mechanisms.

\section{Conclusion and Future Work}
Analyzing 1,469 Rust RFCs, we show that governance outcomes are observable in the deliberative process. Participation, influence, and emotional dynamics distinguish accepted, rejected, and postponed proposals, we also find that postponement is a distinct outcome of deliberation: postponed proposals draw participation like accepted ones, tone like rejected ones, and the most confusion among the group. We call this state governance debt and show that its signs are visible within 30 days. We also find that discussion tone is the most robust correlate of acceptance, surviving within-author comparisons in which engagement differences weaken. 

Future works will evaluate the formulations across other formal governance systems (e.g., Python PEPs, Swift Evolution, and Kubernetes KEPs), and evaluate the evolution of these metrics in deliberative processes.

\section*{Data Availability}
Our data, analysis scripts, and results are available in the replication package~\cite{rrgc2026}.

\bibliography{references}

\end{document}